\pdfoutput=1
\documentclass[11pt]{article}
\usepackage[T1]{fontenc}
\usepackage[a4paper,textwidth=33pc,textheight=50\baselineskip,top=1.15in,headsep=2pc,footskip=3pc]{geometry}
\usepackage{amsmath,amsthm,mathtools}
\usepackage{newpxtext}
\usepackage[varbb]{newpxmath}
\usepackage{booktabs,graphicx,xcolor}
\usepackage[final,protrusion=true,expansion=true,tracking=true]{microtype}
\SetTracking{encoding=*,shape=sc}{40}
\usepackage{etoolbox,tikz}
\usepackage{pdfrender}
\definecolor{threadred}{HTML}{B0272E}
\usepackage[labelfont={sc},font={small},labelsep=period,skip=6pt]{caption}
\usepackage{enumitem}
\usepackage{float}
\setlist[enumerate]{leftmargin=1.8em,itemsep=2pt,topsep=4pt,label={\normalfont(\roman*)}}
\usepackage{titlesec}
\titleformat{\section}{\normalfont\large\scshape\centering}{\thesection.}{0.5em}{\MakeLowercase}
\titlespacing*{\section}{0pt}{2.2\baselineskip plus 4pt minus 2pt}{1.0\baselineskip}
\titleformat{\subsection}{\normalfont\itshape}{\thesubsection.}{0.5em}{}
\titlespacing*{\subsection}{0pt}{1.4\baselineskip plus 2pt minus 2pt}{0.6\baselineskip}
\titleformat{\paragraph}[runin]{\normalfont\itshape}{}{0pt}{}
\titlespacing*{\paragraph}{0pt}{0.8\baselineskip}{0.6em}
\usepackage{fancyhdr}
\fancypagestyle{plain}{\fancyhf{}\fancyfoot[C]{\footnotesize\thepage}}
\usepackage{hyperref}
\definecolor{navy}{HTML}{1F3A5F}
\hypersetup{
  colorlinks=true,linkcolor=navy,citecolor=navy,urlcolor=navy,
  pdftitle={Tying up loose ends. Boundary conditions for splines and Gaussian processes},
  pdfauthor={Lars Lau Raket}
}
\newtheoremstyle{plainsc}{0.9\baselineskip}{0.9\baselineskip}{\itshape}{}{\scshape}{.}{0.6em}{\thmname{#1}\thmnumber{ #2}\thmnote{ \normalfont(#3)}}
\newtheoremstyle{defsc}{0.9\baselineskip}{0.9\baselineskip}{\normalfont}{}{\scshape}{.}{0.6em}{\thmname{#1}\thmnumber{ #2}\thmnote{ \normalfont(#3)}}
\theoremstyle{plainsc}
\newtheorem{theorem}{Theorem}[section]
\newtheorem{proposition}[theorem]{Proposition}
\newtheorem{corollary}[theorem]{Corollary}
\theoremstyle{defsc}
\newtheorem{definition}[theorem]{Definition}
\newtheorem{example}[theorem]{Example}

\makeatletter
\renewenvironment{proof}[1][\proofname]{\par\pushQED{\qed}\normalfont\topsep6\p@\@plus6\p@\relax
  \trivlist\item[\hskip\labelsep\itshape#1.]\ignorespaces}{\popQED\endtrivlist\@endpefalse}
\renewcommand{\maketitle}{%
  \thispagestyle{plain}%
  \begin{center}
  \vspace*{1.5\baselineskip}
\def\threadsize{24}
\def\threadfull{\fill[threadred] (-148.049,2.820) .. controls (-147.563,2.928) and (-147.077,3.037) .. (-146.591,3.145) .. controls (-146.104,3.254) and (-145.618,3.362) .. (-145.132,3.468) .. controls (-144.646,3.575) and (-144.159,3.680) .. (-143.673,3.782) .. controls (-143.186,3.884) and (-142.700,3.984) .. (-142.213,4.079) .. controls (-141.726,4.175) and (-141.239,4.267) .. (-140.752,4.354) .. controls (-140.265,4.441) and (-139.778,4.524) .. (-139.290,4.600) .. controls (-138.802,4.676) and (-138.314,4.746) .. (-137.826,4.809) .. controls (-137.338,4.872) and (-136.849,4.928) .. (-136.360,4.976) .. controls (-135.872,5.025) and (-135.384,5.066) .. (-134.896,5.103) .. controls (-134.408,5.140) and (-133.920,5.173) .. (-133.434,5.203) .. controls (-132.947,5.233) and (-132.460,5.261) .. (-131.974,5.289) .. controls (-131.488,5.316) and (-131.003,5.344) .. (-130.518,5.374) .. controls (-130.034,5.403) and (-129.550,5.435) .. (-129.067,5.471) .. controls (-128.584,5.507) and (-128.101,5.547) .. (-127.620,5.594) .. controls (-127.138,5.641) and (-126.657,5.694) .. (-126.178,5.755) .. controls (-125.698,5.817) and (-125.219,5.887) .. (-124.741,5.968) .. controls (-124.263,6.049) and (-123.787,6.141) .. (-123.307,6.243) .. controls (-122.827,6.345) and (-122.345,6.455) .. (-121.861,6.567) .. controls (-121.377,6.678) and (-120.890,6.791) .. (-120.400,6.897) .. controls (-119.911,7.003) and (-119.418,7.103) .. (-118.923,7.189) .. controls (-118.427,7.274) and (-117.929,7.346) .. (-117.427,7.396) .. controls (-116.925,7.446) and (-116.420,7.473) .. (-115.911,7.471) .. controls (-115.403,7.468) and (-114.891,7.435) .. (-114.378,7.363) .. controls (-113.864,7.291) and (-113.348,7.180) .. (-112.832,7.023) -- (-113.168,5.923) .. controls (-113.624,6.062) and (-114.080,6.162) .. (-114.539,6.228) .. controls (-114.998,6.294) and (-115.458,6.328) .. (-115.922,6.334) .. controls (-116.386,6.341) and (-116.853,6.321) .. (-117.323,6.281) .. controls (-117.794,6.240) and (-118.267,6.180) .. (-118.744,6.105) .. controls (-119.221,6.031) and (-119.701,5.942) .. (-120.183,5.848) .. controls (-120.666,5.753) and (-121.151,5.651) .. (-121.639,5.550) .. controls (-122.127,5.449) and (-122.617,5.349) .. (-123.110,5.257) .. controls (-123.602,5.164) and (-124.098,5.081) .. (-124.592,5.011) .. controls (-125.087,4.941) and (-125.580,4.882) .. (-126.072,4.833) .. controls (-126.565,4.784) and (-127.056,4.744) .. (-127.547,4.710) .. controls (-128.038,4.677) and (-128.528,4.651) .. (-129.017,4.629) .. controls (-129.506,4.607) and (-129.994,4.590) .. (-130.482,4.574) .. controls (-130.969,4.559) and (-131.456,4.546) .. (-131.942,4.533) .. controls (-132.429,4.520) and (-132.915,4.506) .. (-133.400,4.490) .. controls (-133.885,4.475) and (-134.370,4.456) .. (-134.854,4.433) .. controls (-135.339,4.410) and (-135.823,4.382) .. (-136.306,4.347) .. controls (-136.790,4.312) and (-137.273,4.270) .. (-137.757,4.219) .. controls (-138.241,4.169) and (-138.725,4.111) .. (-139.210,4.046) .. controls (-139.694,3.981) and (-140.179,3.910) .. (-140.664,3.833) .. controls (-141.149,3.756) and (-141.635,3.674) .. (-142.120,3.586) .. controls (-142.606,3.499) and (-143.091,3.407) .. (-143.577,3.312) .. controls (-144.063,3.216) and (-144.549,3.117) .. (-145.035,3.015) .. controls (-145.521,2.913) and (-146.007,2.809) .. (-146.493,2.703) .. controls (-146.979,2.596) and (-147.465,2.489) .. (-147.951,2.380) -- cycle; \draw[thread,line cap=butt] (-113.000,6.473) .. controls (-112.333,6.270) and (-111.667,5.985) .. (-111.000,5.600) .. controls (-105.000,2.135) and (-99.000,-9.452) .. (-93.000,-5.500) .. controls (-88.333,-2.426) and (-83.667,10.049) .. (-79.000,16.000) .. controls (-72.000,24.927) and (-65.000,19.175) .. (-58.000,5.500) .. controls (-54.000,-2.314) and (-50.000,-12.716) .. (-46.000,-6.000) .. controls (-43.000,-0.963) and (-40.000,13.703) .. (-37.000,16.000) .. controls (-32.667,19.318) and (-28.333,-3.169) .. (-24.000,-5.000) .. controls (-20.000,-6.690) and (-16.000,9.220) .. (-12.000,15.000) .. controls (-7.000,22.226) and (-2.000,13.624) .. (3.000,9.600) .. controls (6.667,6.649) and (10.333,6.161) .. (14.000,5.600) .. controls (17.667,5.039) and (21.333,4.406) .. (25.000,1.600) .. controls (28.333,-0.951) and (31.667,-5.297) .. (35.000,-6.000) .. controls (39.000,-6.844) and (43.000,-2.442) .. (47.000,6.000) .. controls (50.333,13.035) and (53.667,22.876) .. (57.000,16.000) .. controls (59.333,11.187) and (61.667,-1.817) .. (64.000,-5.500) .. controls (68.333,-12.340) and (72.667,12.965) .. (77.000,16.000) .. controls (81.333,19.035) and (85.667,-0.200) .. (90.000,-5.500) .. controls (92.833,-8.965) and (95.667,-6.472) .. (98.500,-3.000) .. controls (100.500,-0.549) and (102.500,2.390) .. (104.500,5.600) .. controls (106.167,8.275) and (107.833,11.137) .. (109.500,14.000);}
\def\threadfans{\draw[fan,fanthin] (-178.000,5.600) .. controls (-168.000,2.985) and (-158.000,0.371) .. (-148.000,2.600); \draw[fan,fanthin] (-184.000,-5.425) .. controls (-172.000,-2.750) and (-160.000,-0.075) .. (-148.000,2.600); \draw[fan] (109.500,14.000) .. controls (122.833,36.901) and (136.167,21.250) .. (149.500,5.600); \draw[fan] (109.500,14.000) .. controls (120.167,32.321) and (130.833,41.481) .. (141.500,41.481); \draw[fan] (109.500,14.000) .. controls (114.833,23.160) and (120.167,32.321) .. (125.500,41.481);}
\def\threadover{\draw[thread,line cap=butt] (-113.000,6.473) .. controls (-112.333,6.270) and (-111.667,5.985) .. (-111.000,5.600) .. controls (-107.633,3.656) and (-104.267,-0.846) .. (-100.900,-3.724); \draw[thread] (-58.700,6.841) .. controls (-58.467,6.403) and (-58.233,5.956) .. (-58.000,5.500) .. controls (-54.000,-2.314) and (-50.000,-12.716) .. (-46.000,-6.000) .. controls (-45.567,-5.272) and (-45.133,-4.344) .. (-44.700,-3.281); \draw[thread] (-37.900,14.962) .. controls (-37.600,15.417) and (-37.300,15.770) .. (-37.000,16.000) .. controls (-34.700,17.761) and (-32.400,12.253) .. (-30.100,6.422); \draw[thread] (7.300,7.117) .. controls (9.533,6.256) and (11.767,5.942) .. (14.000,5.600) .. controls (16.500,5.218) and (19.000,4.801) .. (21.500,3.686); \draw[thread] (48.100,8.397) .. controls (49.133,10.696) and (50.167,13.059) .. (51.200,14.902); \draw[thread] (68.300,-3.706) .. controls (69.133,-2.077) and (69.967,0.075) .. (70.800,2.364); \draw[thread] (76.000,14.929) .. controls (76.333,15.401) and (76.667,15.767) .. (77.000,16.000) .. controls (79.667,17.868) and (82.333,11.302) .. (85.000,4.739); \draw[thread] (98.000,-3.602) .. controls (98.167,-3.405) and (98.333,-3.204) .. (98.500,-3.000) .. controls (100.100,-1.039) and (101.700,1.234) .. (103.300,3.708); \draw[thread] (106.100,8.219) .. controls (107.233,10.107) and (108.367,12.053) .. (109.500,14.000);}
  \begin{tikzpicture}[x=1pt,y=1pt,
     thread/.style={threadred,line width=1.15pt,line cap=round,line join=round},
     fan/.style={threadred,line width=0.85pt,dash pattern=on 2.4pt off 1.6pt},
     fanthin/.style={line width=0.4pt,dash pattern=on 2pt off 1.4pt}]
   \path[use as bounding box] (-112,-9) rectangle (112,22);
   \begin{pgfinterruptboundingbox}\threadfull\threadfans\end{pgfinterruptboundingbox}
   \node[anchor=base,inner sep=0pt] at (0,0)
     {\fontsize{\threadsize}{\threadsize}\selectfont\scshape
      \textpdfrender{TextRenderingMode=Stroke,LineWidth=1.2pt,LineJoinStyle=1,StrokeColor=white}{\lowercase{Tying up loose ends}}};
   \node[anchor=base,inner sep=0pt] at (0,0)
     {\fontsize{\threadsize}{\threadsize}\selectfont\scshape\lowercase{Tying up loose ends}};
   \begin{pgfinterruptboundingbox}\threadover\end{pgfinterruptboundingbox}
  \end{tikzpicture}\par
  \vspace{0.45\baselineskip}
  {\large\itshape Boundary conditions for splines and Gaussian processes\par}
  \vspace{1.6\baselineskip}
  {\scshape\lowercase{Lars Lau Raket}\par}
  \vspace{2\baselineskip}
  \end{center}}
\renewenvironment{abstract}{%
  \begin{center}\begin{minipage}{0.86\textwidth}\small
  \noindent{\scshape\lowercase{Abstract.}}\enspace\ignorespaces}{\end{minipage}\end{center}\vspace{-0.4\baselineskip}}
\makeatother
\newcommand{\exampleendmark}{\,\tikz[baseline=-0.4ex]{\draw[line width=0.5pt] (0,0) circle (1.5pt);}}
\AtEndEnvironment{example}{\hfill\exampleendmark}
\AtBeginEnvironment{thebibliography}{\small\setlength{\itemsep}{1pt plus 1pt}}
\DeclareMathOperator{\rank}{rank}
\DeclareMathOperator{\ran}{range}
\DeclareMathOperator{\dom}{dom}
\DeclareMathOperator{\diag}{diag}
\DeclareMathOperator{\spn}{span}
\newcommand{\R}{\mathbb R}
\newcommand{\dd}{\,\mathrm d}
\newcommand{\T}{\mathsf T}
\newcommand{\kD}{k_{\mathrm D}}

\title{Tying up loose ends\\[6pt]
  {\large Boundary conditions for splines and Gaussian processes}}
\author{Lars Lau Raket}
\date{}

\begin{document}
\maketitle

\begin{abstract}
Every spline has boundary conditions, but most people ignore them.
Conditional on their endpoint values and first $m-1$ derivatives, all Gaussian
spline processes of order $2m$ have the same law: the Hermite interpolant plus a
clamped Gaussian bridge. The strictly positive real self-adjoint realizations of
$(-1)^m\mathrm d^{2m}/\mathrm ds^{2m}$ on $[0,1]$ correspond one-to-one to the
positive semidefinite $2m\times2m$ endpoint covariance matrices $C$. Boundary
conditions restrict the endpoint state to a subspace and add a quadratic form on
it. This formulation includes nonnegative realizations with a null space, such as
the natural cubic spline with its unpenalized lines. For a spline process, the exact
nodal precision on any mesh is the assembled stiffness matrix with only the
endpoint block modified. Each curve contributes a single realization of the
endpoint state, regardless of sampling density. Replicate curves allow estimation
of $C$.
\end{abstract}
\begin{center}\begin{minipage}{0.86\textwidth}\small\noindent
{\scshape keywords.}\enspace Smoothing spline; Gaussian process; boundary condition;
Green's function; self-adjoint extension; B-spline.\end{minipage}\end{center}

\section{Introduction}\label{sec:introduction}

The cubic smoothing spline on $[0,1]$ minimizes
\[
 \sum_i\{y_i-f(s_i)\}^2+\lambda\int_0^1 f''(s)^2\dd s .
\]
If all observations lie strictly inside the interval, the \emph{natural cubic
spline} satisfies $f''=f'''=0$ at both ends. Nobody imposed these conditions.
They follow from the minimization. At an observed endpoint, $f''$ still vanishes
but $f'''$ need not.

The posterior mean of integrated Brownian motion observed with Gaussian noise is a
cubic smoothing spline~\cite{kimeldorf1970,wahba1990}. Unlike the natural spline,
it starts at zero with zero slope. Both use the operator $\mathrm d^4/\mathrm ds^4$
but differ in their boundary conditions. Giving $f(0)$ and $f'(0)$ a diffuse prior
recovers the natural spline~\cite{wahba1990}. We characterize the boundary
conditions that give rise to covariance functions and derive the corresponding
spline penalties.

For $m\ge1$, the penalty $\int(f^{(m)})^2$ gives smoothing
splines of degree $2m-1$, and one corresponding process is $(m-1)$-times integrated
Brownian motion, whose covariance is the Green's function of
$(-1)^m\mathrm d^{2m}/\mathrm ds^{2m}$ with the left end clamped and the right end free.

The strictly positive self-adjoint realizations of
$(-1)^m\mathrm d^{2m}/\mathrm ds^{2m}$ correspond one-to-one to the
covariance matrices $C\succeq0$ of the endpoint values and first $m-1$ derivatives.
The case $m=1$ is known~\cite{raket2026classification}. Subtracting the line
joining the endpoints from Brownian motion leaves a Brownian bridge independent of
the endpoint values. At order $2m$, subtracting the Hermite polynomial matching the
value and first $m-1$ derivatives at each end leaves a clamped bridge independent
of the endpoint state.
In the cubic case $m = 2$, $C$ has ten free entries.

The bending energy $\int(f^{(m)})^2$ is common to all these penalties.
Hard constraints, such as clamping or periodicity, restrict the endpoint state to a
subspace $V$; soft constraints, such as an elastic end, add a quadratic cost $P$ on $V$.
In smoothing, the conditions on derivatives of order $m$ and higher follow from
minimization.

In operator terms, Theorem~\ref{thm:classification} gives the strictly positive
part of the Krein--Birman--Vishik parametrization of nonnegative
extensions~\cite{krein1947,vishik1952,birman1956,grubb2009} in Hermite coordinates.
Clamping gives the Friedrichs extension. Allowing all endpoint states and
subtracting the bending energy of their Hermite interpolant gives
the Krein--von Neumann extension. The positivity test in Proposition~\ref{prop:chart}
appears in~\cite{granovskyi2018}.

Reinsch's algorithm already fits the natural spline in $O(n)$
time~\cite{reinsch1967}, and integrated Brownian motion has a state-space
representation~\cite{wecker1983,kohn1987}. Even for coupled ends, only the
$2m\times2m$ endpoint block of the exact nodal precision changes.

Parametrizing boundary conditions by $C$ gives them a direct statistical
interpretation. The matrix determines both the distribution of the endpoint state
and the penalty on it. For a single curve and fixed process and noise scales, the
maximum likelihood estimate of an unrestricted endpoint covariance has rank at most
one, regardless of sampling density.

\paragraph{Notation.} Fix $m\ge1$. For $f\in H^m(0,1)$ write the \emph{endpoint state}
\[
 \gamma f=\bigl(f(0),f'(0),\dots,f^{(m-1)}(0),\ f(1),f'(1),\dots,f^{(m-1)}(1)\bigr)^\T\in\R^{2m}.
\]
We use the same notation $\gamma$ for the endpoint traces of functions in $C^{m-1}[0,1]$.
For $f\in H^{2m}(0,1)$ define the \emph{conormal traces} $d_f\in\R^{2m}$ by
\[
 (d_f)_i=(-1)^{m-1-i}f^{(2m-1-i)}(0),\quad (d_f)_{m+i}=(-1)^{m-i}f^{(2m-1-i)}(1),
 \quad i=0,\dots,m-1 .
\]
Integrating by parts $m$ times gives Green's identity
\begin{equation}\label{eq:green}
 \int_0^1 f^{(m)}g^{(m)}\dd s=(-1)^m\int_0^1 f^{(2m)}g\dd s-d_f^\T\gamma g .
\end{equation}
Let $H=(H_1,\dots,H_{2m})^\T$ be the Hermite basis of the polynomials of degree at most
$2m-1$, defined by $\gamma H_j=e_j$. Write $(\mathcal Ey)(s)=H(s)^\T y$, so that
$\gamma\mathcal Ey=y$, and define the \emph{Hermite bending matrix}
\[
 Q=\int_0^1 H^{(m)}H^{(m)\T}\dd s .
\]
Among $f\in H^m$ with $\gamma f=y$, the Hermite interpolant $\mathcal Ey$
uniquely minimizes $\int(f^{(m)})^2$, at cost $y^\T Qy$. Thus $Q\succeq0$ has rank $m$ and kernel
$\{\gamma p:\deg p<m\}$. Let $\kD$ be the Green's function of
$(-1)^m\mathrm d^{2m}/\mathrm ds^{2m}$ under the \emph{clamped} conditions $\gamma f=0$,
and call $H^m_0(0,1)=\{h\in H^m:\gamma h=0\}$ the clamped subspace.

\begin{example}[The cubic case]\label{ex:cubic}
At $m=2$, the endpoint state and the conormal traces are
\[
 \gamma f=(f(0),f'(0),f(1),f'(1))^\T,\qquad d_f=(-f'''(0),f''(0),f'''(1),-f''(1))^\T.
\]
The Hermite basis is
$H_1=1-3s^2+2s^3$, $H_2=s-2s^2+s^3$, $H_3=3s^2-2s^3$, $H_4=-s^2+s^3$, and
\begin{gather*}
 Q=\begin{pmatrix}12&6&-12&6\\6&4&-6&2\\-12&-6&12&-6\\6&2&-6&4\end{pmatrix},\\
 \kD(s,t)=\tfrac16\,(s\wedge t)^2\bigl(1-(s\vee t)\bigr)^2\bigl[3(s\vee t)-(2(s\vee t)+1)(s\wedge t)\bigr],
\end{gather*}
where $s\wedge t=\min(s,t)$ and $s\vee t=\max(s,t)$. A unit load at $t$ deflects a
clamped beam by $\kD(s,t)$ at $s$. For $m=1$ we get $H=(1-s,s)^\T$,
$Q=\begin{psmallmatrix}1&-1\\-1&1\end{psmallmatrix}$ and the Brownian bridge
$\kD(s,t)=s\wedge t-st$~\cite{raket2026classification}.
\end{example}

\begin{definition}
A \emph{spline covariance} of order $2m$ is the Green's function of a strictly positive
real self-adjoint extension of the minimal operator $f\mapsto(-1)^mf^{(2m)}$ on
$H^{2m}_0(0,1)$, the functions in $H^{2m}$ whose value and first $2m-1$ derivatives
vanish at both ends. A centered Gaussian process with such a covariance is a \emph{Gaussian spline
process}, or simply a \emph{spline process}.
\end{definition}

\section{The classification}\label{sec:classification}

\begin{theorem}[Endpoint classification]\label{thm:classification}
For $C\succeq0$ put
\begin{equation}\label{eq:kernel}
 K_C(s,t)=\kD(s,t)+H(s)^\T C\,H(t).
\end{equation}
The map $C\mapsto K_C$ is a bijection from the positive semidefinite $2m\times2m$
matrices onto the spline covariances of order $2m$, with inverse
$C=\gamma_s\gamma_tK_C$. Let $X_C$ be a centered
Gaussian process with covariance $K_C$, write $V=\ran C$, and let $C^\dagger$
act as the inverse on $V$ and as zero on $V^\perp$.
\begin{enumerate}
\item \emph{Process.} $X_C=B+\mathcal EY$, where $Y=\gamma X_C\sim N(0,C)$ and
$B$ is an independent centered Gaussian bridge with covariance $\kD$.
\item \emph{Penalty.} $K_C$ is the reproducing kernel of
$\mathcal H_C=\{f\in H^m:\gamma f\in V\}$ with squared norm
\begin{equation}\label{eq:energy}
\begin{split}
 q_C[f]&=\int_0^1\bigl|(f-\mathcal E\gamma f)^{(m)}\bigr|^2\dd s+(\gamma f)^\T C^\dagger\gamma f\\
 &=\int_0^1|f^{(m)}|^2\dd s+(\gamma f)^\T(C^\dagger-Q)\gamma f.
\end{split}
\end{equation}
\item \emph{Boundary conditions.} $K_C$ is the Green's function of the strictly
positive self-adjoint operator $\mathcal L_C f=(-1)^mf^{(2m)}$ with domain
\begin{equation}\label{eq:domain}
 \dom(\mathcal L_C)=\{f\in H^{2m}(0,1):\ \gamma f=C\,(d_f+Q\gamma f)\}.
\end{equation}
\end{enumerate}
\end{theorem}

\begin{proof}
\emph{The form.} Write $f=h+\mathcal Ey$ uniquely with $h\in H^m_0$ and
$y=\gamma f\in V$. By \eqref{eq:green}, $\int h^{(m)}(\mathcal Ey)^{(m)}=0$:
both $(\mathcal Ey)^{(2m)}$ and $\gamma h$ vanish. Since
$\int|(\mathcal Ey)^{(m)}|^2=y^\T Qy$, the two expressions in \eqref{eq:energy}
agree. Coercivity on $H^m_0$ and positive definiteness of $C^\dagger$ on $V$
make $q_C$ closed and coercive on $\mathcal H_C$.

\emph{The operator.} Testing against compactly supported smooth functions gives
$(-1)^mf^{(2m)}\in L^2$ on the operator domain, hence $f\in H^{2m}$. For such
$f\in\mathcal H_C$ and any $g\in\mathcal H_C$, \eqref{eq:green} gives
\[
 q_C(f,g)=(-1)^m\int f^{(2m)}g+\{(C^\dagger-Q)\gamma f-d_f\}^\T\gamma g .
\]
As $\gamma g$ ranges over $V$, the boundary term vanishes precisely when
\[
 C^\dagger\gamma f=\Pi_V(d_f+Q\gamma f),
\]
with $\Pi_V$ the orthogonal projection
onto $V$. Multiply by $C$ to obtain \eqref{eq:domain}. Conversely,
\eqref{eq:domain} forces $\gamma f\in V$ and applying $C^\dagger$ recovers the
projected condition.

\emph{The kernel and the process.} The clamped part of $K_C(\cdot,t)$ is
$\kD(\cdot,t)$ and its endpoint state is $CH(t)$. For
$f=h+\mathcal Ey\in\mathcal H_C$,
\[
 q_C\bigl(K_C(\cdot,t),f\bigr)=h(t)+\bigl(CH(t)\bigr)^\T C^\dagger y=h(t)+H(t)^\T y=f(t).
\]
Thus $K_C$ reproduces $\mathcal H_C$ and represents $\mathcal L_C^{-1}$.
The covariances of the independent summands in (i) add to $K_C$.
Since $\kD$ is the reproducing kernel of $H^m_0$ with norm $\|h^{(m)}\|_2$, the
increments of $B^{(m-1)}$ have variance at most $|t-s|$; by Kolmogorov's theorem
$B$ has a modification with $C^{m-1}$ paths, which we use throughout. Then
$\gamma B=0$ almost surely, so $\gamma X_C=Y$. In particular, conditional on
$\gamma X_C=y$, the mean is $\mathcal Ey$ and the covariance is $\kD$,
regardless of $C$.

\emph{Completeness.} For any strictly positive real self-adjoint realization
$\mathcal L$ and the clamped realization $\mathcal L_{\mathrm D}$,
$\mathcal L^{-1}g$ and $\mathcal L_{\mathrm D}^{-1}g$ have the same $2m$th
derivative for every $g\in L^2$. Their difference lies in $\ran\mathcal E$.
By self-adjointness, $\mathcal L^{-1}-\mathcal L_{\mathrm D}^{-1}
=\mathcal EC\mathcal E^*$ for a unique symmetric $C$, where
$\mathcal E^*g=\int_0^1Hg$. Thus $\mathcal L^{-1}$ has kernel \eqref{eq:kernel}.

This positive semidefinite kernel has continuous mixed partials
$\partial_s^i\partial_t^j$ for $i,j<m$ on $[0,1]^2$. Approximate $a^\T\gamma$,
$a\in\R^{2m}$, by one-sided difference quotients. Their nonnegative quadratic
forms in $K_C$ converge to $a^\T(\gamma_s\gamma_tK_C)a=a^\T Ca$, since
$\gamma_s\gamma_t\kD=0$. Hence $C\succeq0$, and the kernel determines both $C$
and $\mathcal L$.
\end{proof}

For integrated Brownian motion $X(s)=\int_0^s W(u)\dd u$, only the last two
coordinates of $\gamma X=(0,0,X(1),X'(1))^\T$ are random. Its covariance
$\int_0^{s\wedge t}(s-u)(t-u)\dd u$ is the Green's function with the left
end clamped and the right end free: as a function of $s$ it has zero value
and slope at $0$, zero second and third derivatives at $1$ for $0<t<1$,
and a unit jump in its third derivative at $t$.

\begin{corollary}[A beam inside integrated Brownian motion]\label{cor:ibm}
The process $B=X-H_3X(1)-H_4X'(1)$ has covariance $\kD$ and is independent of $(X(1),X'(1))$, whose
covariance is $\begin{psmallmatrix}1/3&1/2\\1/2&1\end{psmallmatrix}$.
\end{corollary}

Conditioning on $X(1)$ alone would leave the slope random.

\section{Boundary conditions as a penalty}\label{sec:chart}

Let $V$ be the subspace of allowed endpoint states and $P$ the symmetric operator
defining the boundary penalty on $V$. Extend $P$ by zero on $V^\perp$ when needed.

\begin{proposition}[The $(V,P)$ chart]\label{prop:chart}
Let the columns of $U$ form an orthonormal basis of $V\subseteq\R^{2m}$.
For $P$ as above, consider $f\mapsto(-1)^mf^{(2m)}$ on $H^{2m}$ subject to
\begin{equation}\label{eq:VP}
 \gamma f\in V,\qquad \Pi_V\,d_f=P\,\gamma f .
\end{equation}
This realization is self-adjoint. It is
\begin{enumerate}
\item strictly positive if and only if $U^\T(P+Q)U\succ0$. Its Green's function is then
$K_C$ with
\begin{equation}\label{eq:CfromP}
 C=U\bigl(U^\T(P+Q)U\bigr)^{-1}U^\T,\qquad
 P=C^\dagger-Q\quad\text{as forms on }V;
\end{equation}
\item nonnegative if and only if $U^\T(P+Q)U\succeq0$. Its null space is then
\begin{equation}\label{eq:null}
 \bigl\{\mathcal Ey:\ y\in V,\ \Pi_V(P+Q)y=0\bigr\},
\end{equation}
of dimension $\dim\ker\bigl(U^\T(P+Q)U\bigr)$.
\end{enumerate}
Every real self-adjoint realization arises from exactly one pair $(V,P)$.
\end{proposition}

\begin{proof}
Self-adjoint boundary conditions are the Lagrangian subspaces for
$d_f^\T\gamma g-d_g^\T\gamma f$ in the coordinates $(\gamma f,d_f)$.
Projection onto the first factor gives $V$; the induced symmetric map
$\gamma f\mapsto \Pi_Vd_f$ gives $P$. Conversely, \eqref{eq:VP} defines just
such a subspace~\cite{kuchment2004,zettl2005}.

For every $\varepsilon>0$, the trace inequality
\[
 \|\gamma f\|^2\le\varepsilon\|f^{(m)}\|_2^2+c_\varepsilon\|f\|_2^2
\]
ensures that the form is closed and bounded below on $\{f\in H^m:\gamma f\in V\}$.
The operator argument in Theorem~\ref{thm:classification} then gives \eqref{eq:VP}.

By \eqref{eq:green}, the form on $f=h+\mathcal Ey$, $h\in H^m_0$, $y\in V$, is
$\int(f^{(m)})^2+y^\T Py=\int(h^{(m)})^2+y^\T(P+Q)y$. This proves both
positivity tests. In the nonnegative case the sum vanishes exactly when
$h=0$ and $\Pi_V(P+Q)y=0$, giving \eqref{eq:null}. In the strictly positive
case comparison with \eqref{eq:energy} gives \eqref{eq:CfromP}.
\end{proof}

Table~\ref{tab:ends} summarizes the standard cubic boundary conditions. For a beam,
$k_0f(0)^2$ and $r_0f'(0)^2$ are the contributions from a translational and a
rotational spring at the left end. At equilibrium, the shear force and bending
moment balance the spring force and torque:
\[
 f'''(0)=-k_0f(0),\qquad f''(0)=r_0f'(0).
\]
Zero stiffness leaves the corresponding coordinate free; infinite stiffness fixes
it. With elastic ends at both
$s=0$ and $s=1$, $V=\R^4$ and $P=\diag(k_0,r_0,k_1,r_1)$, and if $P+Q\succ0$
then $C=(P+Q)^{-1}$.

\begin{table}[H]
\centering
\caption{Cubic end types at $s=0$. The last column gives the conditions that
\eqref{eq:VP} adds. At $s=1$ use $k_1,r_1$, and the elastic conditions read
$f'''(1)=k_1f(1)$ and $f''(1)=-r_1f'(1)$. The other four types are limits
of the elastic end, with each stiffness $0$ or $\infty$.}
\label{tab:ends}
\renewcommand{\arraystretch}{1.25}
\small\setlength{\tabcolsep}{5pt}
\begin{tabular}{lllll}
\toprule
End & Fixed at $0$ & Penalized & Stiffness $(k_0,r_0)$ & Added by \eqref{eq:VP}\\
\midrule
clamped & $f(0),f'(0)$ & --- & $(\infty,\infty)$ & ---\\
pinned & $f(0)$ & --- & $(\infty,0)$ & $f''(0)=0$\\
sliding & $f'(0)$ & --- & $(0,\infty)$ & $f'''(0)=0$\\
free & --- & --- & $(0,0)$ & $f''(0)=f'''(0)=0$\\
elastic & --- & $k_0f(0)^2+r_0f'(0)^2$ & $(k_0,r_0)$ & $f'''(0)=-k_0f(0)$,\\
 & & & & $f''(0)=r_0f'(0)$\\
\bottomrule
\end{tabular}
\end{table}

Observing $a^\T\gamma X$ with independent Gaussian noise of variance $\sigma^2$
adds $aa^\T/\sigma^2$ to $P$. Conversely, by spectral decomposition, any
$P\succeq0$ can be obtained from noisy observations of linear combinations of the
endpoint state, all with observed value zero. Starting from $P=0$, the resulting
law is proper if and only if these observations identify the null space. Negative
penalties have no such interpretation but are admissible whenever $P+Q$ is
positive definite on $V$.

The ends are \emph{separated} if $V=V_0\oplus V_1$ and $P$ is block diagonal.
For $C\succ0$ this amounts to $P_{01}=0$, where $P_{01}$ is the off-diagonal
$m\times m$ block.

\begin{figure}[tbp]
\centering
\includegraphics[width=\textwidth]{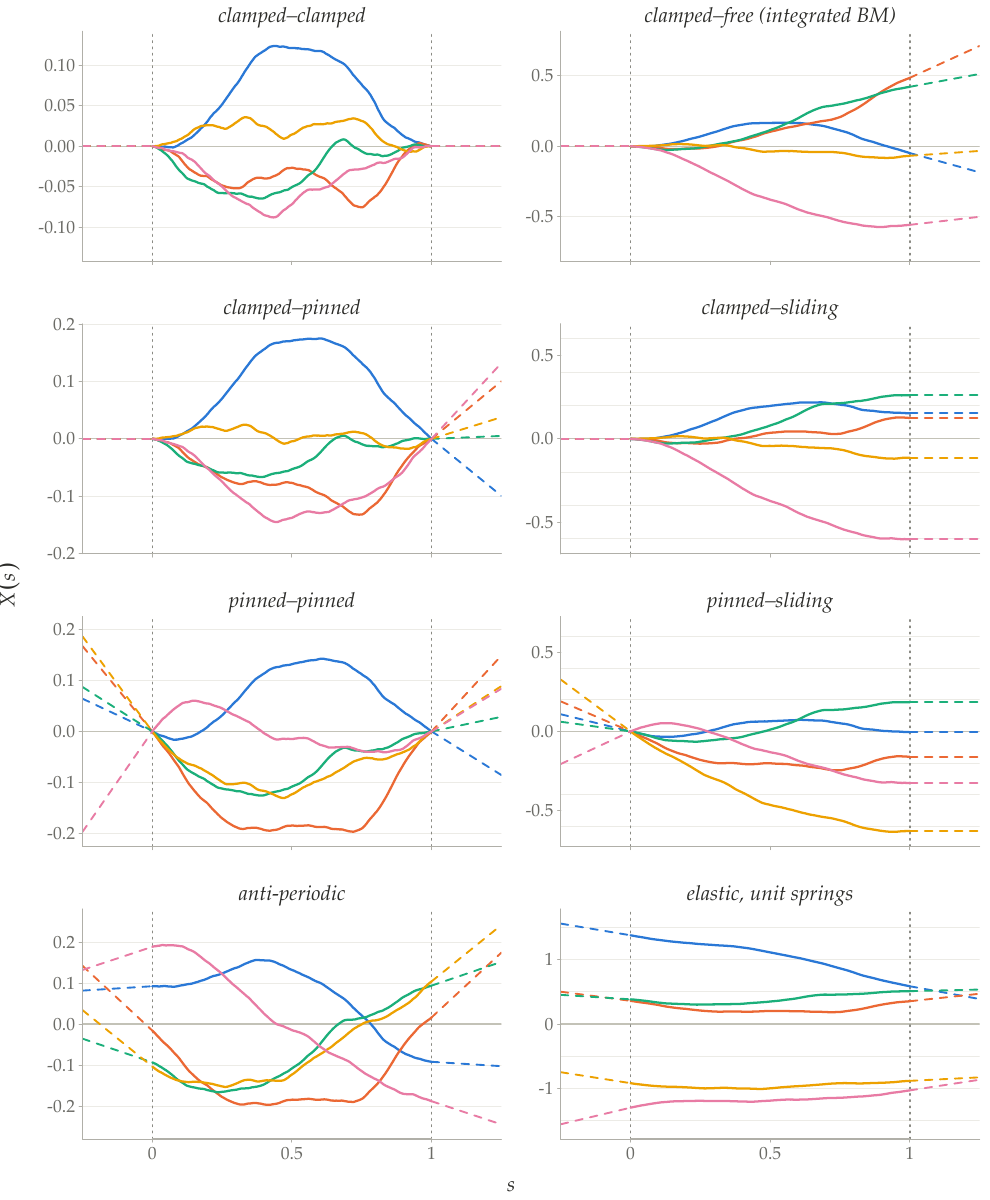}
\caption{Five paths for each strictly positive case in Table~\ref{tab:members},
with all four stiffnesses equal to $1$ in the elastic case. Each color shares one draw of
$(B,\xi)$ across all eight panels. Corollary~\ref{cor:ibm} recovers $B$ from
the clamped--free path. Dotted lines mark $s=0$ and $s=1$; dashed tangents
show the endpoint slopes. Vertical scales vary by panel.}
\label{fig:samples}
\end{figure}

\subsection{Null spaces}\label{sec:nullspaces}

\begin{corollary}[Null spaces are polynomials of low degree]\label{cor:nullpoly}
If $P\succeq0$ on $V$, the null space consists of the polynomials $p$ of degree below
$m$ with $\gamma p\in V$ and $P\gamma p=0$.
\end{corollary}

\begin{proof}
For $y\in V$, both terms in $y^\T(P+Q)y$ are nonnegative. Their sum vanishes
exactly when $Py=Qy=0$, and $\ker Q=\{\gamma p:\deg p<m\}$.
\end{proof}

For cubics, the natural spline
$(V,P)=(\R^4,0)$ leaves all lines unpenalized, a periodic spline only constants,
and a single height spring at $s=0$ the lines through the origin.

For a nonnegative realization the smoothing fit is unique if the data identify
the null space. In a mixed model its basis functions serve as fixed effects.
Put $\mathcal N=U\ker\bigl(U^\T(P+Q)U\bigr)$ and choose any complement
$M$ of $\mathcal N$ in $V$. Write
${f=B+\mathcal E\beta+\mathcal Eu}$, with a flat prior on $\beta\in\mathcal N$ and $u\in M$
centered Gaussian, independent of $B$, with precision $P+Q$ as a form on $M$. Changing complements changes the random part
only by a term in the fixed-effect space. The fit and restricted likelihood are
unchanged~\cite{ansley1985}. For the natural cubic, taking the two right-end
coordinates as $M$ gives integrated Brownian motion plus a free line~\cite{wahba1990}.

For $P=0$ and a coordinate subspace $V$, strict positivity reduces to Pólya's
interpolation criterion.

\begin{corollary}[Coordinate conditions]\label{cor:polya}
At $i=0,1$ impose $f^{(j)}(i)=0$ for ${j\in S_i\subseteq\{0,\dots,m-1\}}$,
with $P=0$ on the remaining coordinates. Strict positivity holds if and only if
\[
 \#\{j\in S_0: j<k\}+\#\{j\in S_1: j<k\}\ \ge\ k\qquad\text{for every }k=1,\dots,m .
\]
\end{corollary}

\begin{proof}
By Corollary~\ref{cor:nullpoly} we need only rule out nonzero polynomials of
degree below $m$ satisfying the constraints. If the inequality fails at $k$,
fewer than $k$ constraints act on the $k$-dimensional space of polynomials of
degree below $k$; higher derivatives vanish identically. A nonzero polynomial
survives. Conversely, retain the $m$ lowest-order constraints. They still satisfy
the inequalities, which are Pólya's sufficient condition for two-point Birkhoff
interpolation~\cite{polya1931,lorentz1983}. Only $p=0$ remains. (Pólya's paper is about beam
bending, so this corollary is, fittingly, his.)
\end{proof}

Up to reflection, two of the three Dirichlet--Neumann pairings are strictly
positive at $m=1$. At $m=2$, six of ten are: the four with a clamped end, pinned--pinned and
pinned--sliding. The null spaces are $\spn\{1,s\}$ for free--free,
$\spn\{1-s\}$ for free--pinned and $\spn\{1\}$ for free--sliding and
sliding--sliding. Two slopes, after all, cannot fix a constant.

For periodic cubics, $V=\{(a,b,a,b)^\T:a,b\in\R\}$ ties $f$ and $f'$.
With $P=0$, the remaining conditions $f''(0)=f''(1)$ and $f'''(0)=f'''(1)$
follow from $\Pi_Vd_f=0$. The bending cost is $12b^2$, so the common slope is
$N(0,1/12)$ whichever complement we choose for the free constants. The
anti-periodic case ${V=\{(a,b,-a,-b)^\T:a,b\in\R\}}$ is strictly positive.
For strictly positive cases with $P=0$, Table~\ref{tab:members} uses
$C=U(U^\T QU)^{-1}U^\T$. For coordinate subspaces this simply inverts the
principal submatrix of $Q$ for the free coordinates.

\begin{table}[tbp]
\centering
\caption{Cubic endpoint covariances in the order $(f(0),f'(0),f(1),f'(1))$.
Coordinates fixed at zero have zero covariance. The periodic row gives only the slope
variance, not a covariance for the free constant. The elastic row assumes
$P+Q\succ0$. Clamped--free is integrated Brownian motion. Mirrored pairs, such as
free--clamped, follow from $s\mapsto1-s$.}
\label{tab:members}
\renewcommand{\arraystretch}{1.25}
\small\setlength{\tabcolsep}{5pt}
\begin{tabular}{lll}
\toprule
Ends & Free endpoint state & Covariance\\
\midrule
clamped--clamped & none & --- \\
clamped--free & $f(1),f'(1)$ & $\begin{psmallmatrix}1/3&1/2\\1/2&1\end{psmallmatrix}$\\[3pt]
clamped--pinned & $f'(1)$ & $1/4$\\
clamped--sliding & $f(1)$ & $1/12$\\
pinned--pinned & $f'(0),f'(1)$ & $\begin{psmallmatrix}1/3&-1/6\\-1/6&1/3\end{psmallmatrix}$\\[3pt]
pinned--sliding & $f'(0),f(1)$ & $\begin{psmallmatrix}1&1/2\\1/2&1/3\end{psmallmatrix}$\\[3pt]
anti-periodic & $(f(0),f'(0))=-(f(1),f'(1))$ & $\begin{psmallmatrix}A&-A\\-A&A\end{psmallmatrix}$, \ $A=\diag(\tfrac1{48},\tfrac14)$\\[3pt]
periodic, constants free & $f'(0)=f'(1)$ & $1/12$\\
elastic & all & $(\diag(k_0,r_0,k_1,r_1)+Q)^{-1}$\\
\bottomrule
\end{tabular}
\end{table}

To compare boundary conditions in Figure~\ref{fig:samples}, we used the same
independent draws of $B$ and $\xi\sim N(0,I_{2m})$ in $X_C=B+\mathcal E\,C^{1/2}\xi$
for every $C$.

\section{Exact sparse structure on any mesh}\label{sec:mesh}

Finite elements for this operator are exact at the nodes~\cite{tong1969}.

\begin{theorem}[Mesh exactness]\label{thm:mesh}
Let $0=x_0<x_1<\dots<x_n=1$, $C\succ0$ and $P=C^{-1}-Q$. For $X=X_C$ the
Gaussian vector $Z=(Z_0,\dots,Z_n)$, $Z_k=(X^{(j)}(x_k))_{0\le j<m}$, has precision
\begin{equation}\label{eq:precision}
 A=\sum_{k=1}^n K_e(x_k-x_{k-1})+E^\T PE,\qquad K_e(\Delta)=\Delta^{1-2m}\,D_\Delta QD_\Delta,
\end{equation}
where $D_\Delta=\diag(1,\Delta,\dots,\Delta^{m-1},1,\Delta,\dots,\Delta^{m-1})$.
Assemble each $K_e$ on nodes $k-1,k$ and let $EZ=(Z_0,Z_n)$. For singular $C$,
\eqref{eq:precision} gives the precision form on $EZ\in V=\ran C$, with $P$
from \eqref{eq:CfromP}.
\end{theorem}

\begin{proof}
For the Gaussian vector $Z$ of continuous linear evaluations, $z^\T Az$ is the
squared reproducing kernel norm on its support: the minimum of $q_C[f]$ over
interpolants $f\in\mathcal H_C$ whose nodal states are $z$. By
\eqref{eq:energy} and \eqref{eq:CfromP},
$q_C[f]=\int(f^{(m)})^2+(\gamma f)^\T P\gamma f$. Fixing $z$ fixes $\gamma f$.
On each element the unique minimizer is the Hermite interpolant. Rescaling
to the unit interval multiplies the $j$th trace by $\Delta^j$ and the unit-interval
cost by $\Delta^{1-2m}$, giving $K_e(\Delta)$.
\end{proof}

For $m=2$ the local contribution to the precision is the Euler--Bernoulli beam stiffness,
\[
 K_e(\Delta)=\frac1{\Delta^3}\begin{pmatrix}12&6\Delta&-12&6\Delta\\6\Delta&4\Delta^2&-6\Delta&2\Delta^2\\-12&-6\Delta&12&-6\Delta\\6\Delta&2\Delta^2&-6\Delta&4\Delta^2\end{pmatrix}.
\]
The element matrix alone is singular: every straight line has zero bending energy.

\begin{corollary}[Markov property]\label{cor:markov}
For $C\succ0$, $A$ is block tridiagonal with $m\times m$ blocks except for
$P_{01}$ and its transpose coupling nodes $0$ and $n$, a correction of rank
$2\rank P_{01}\le2m$. Thus $(X,X',\dots,X^{(m-1)})$ is Markov if and only if
$P_{01}=0$, that is, for separated conditions.
\end{corollary}

On any mesh with an interior node, the Gaussian endpoint states are conditionally
independent given the interior states if and only if $P_{01}=0$. In that case the
precision is block tridiagonal on every mesh, giving the Markov property.

For smoothing, restrict the endpoint block to $V$ and add $P$. The same assembly
gives the penalty for nonnegative realizations with a null space
\eqref{eq:null}, including the natural spline $(V,P)=(\R^{2m},0)$. Once the
data identify that space, eliminate the interior nodes first, or use a
Woodbury correction of rank at most $2m$ for the coupling when the banded
system is invertible.

There is no need to put a node at every observation. An element of length
$\Delta$ introduces entries of order $\Delta^{1-2m}$ in the unscaled stiffness
matrix, which can make a fine mesh ill-conditioned. Given the nodal states,
each element carries its Hermite interpolant plus a clamped bridge with
covariance $\Delta^{2m-1}\kD$ in local coordinates. The bridges are independent:
functions supported on distinct elements and vanishing with their first
$m-1$ derivatives at the nodes are orthogonal in \eqref{eq:energy}.

Integrating out each bridge adds a dense covariance block for its observations.
With independent Gaussian measurement errors this gives the exact likelihood
on any mesh and leaves the posterior nodal precision banded apart from the
endpoint block. For prediction within an element, condition its bridge on the
local data and nodal states, then average over the posterior distribution of
those states. For fixed $m$ and bounded work per element (for example, a bounded
number of observations per element), the total cost is $O(n)$.

\begin{figure}[tbp]
\centering
\includegraphics[width=\textwidth]{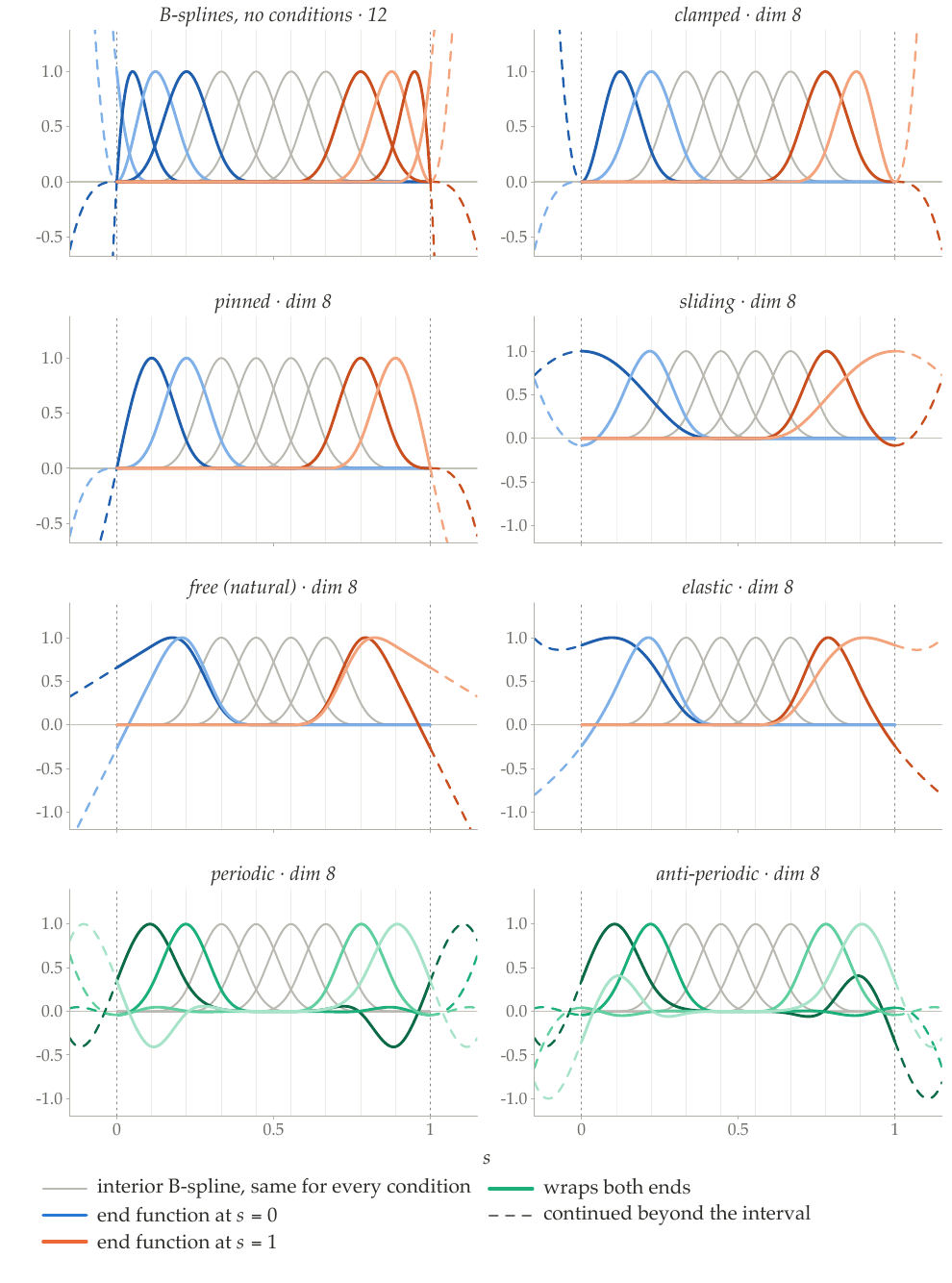}
\caption{Cubic bases with eight interior knots, normalized to unit maximum.
The first panel shows all twelve B-splines; imposing four boundary conditions
leaves eight functions in each other panel. Gray interior B-splines never
change. Blue and orange (two shades each) mark the left and right ends;
green functions wrap around both. Before normalization, the end functions are
the admissible splines nearest in B-spline coefficient space to the four
innermost end B-splines. Dashed lines extend the end cubics, linear at free
ends. Elastic stiffnesses are $k_0=k_1=400$, $r_0=r_1=4$.}
\label{fig:basis}
\end{figure}

\subsection{Regression splines}

In smoothing, the high-order boundary conditions follow from minimization
in the absence of endpoint loads. In unpenalized regression we impose them.
For simple interior knots $0<t_1<\dots<t_K<1$, let $\mathcal S$ be the space of
order-$2m$ splines with its $K+2m$ B-splines. For splines, we evaluate $d_f$
using the one-sided derivatives of the two end pieces. Put
\[
 \mathcal S_{V,P}=\{f\in\mathcal S:\ \gamma f\in V,\ \Pi_Vd_f=P\gamma f\}.
\]
These are $2m$ linear constraints on the coefficients. A pinned cubic end,
for instance, requires both $f=0$ and $f''=0$.

\begin{proposition}[Exact regression splines]\label{prop:regression}
The constraints defining $\mathcal S_{V,P}$ involve only the $2m$ B-splines nearest each
end.
\begin{enumerate}
\item If the realization is strictly positive, with $C$ from \eqref{eq:CfromP}, then
for every $K\ge0$
\[
 \mathcal S_{V,P}=\spn\{K_C(\cdot,t_k):k=1,\dots,K\},\qquad \dim\mathcal S_{V,P}=K.
\]
\item If $K\ge2m$, then $\dim\mathcal S_{V,P}=K$ for every pair $(V,P)$, degenerate or
not.
\end{enumerate}
\end{proposition}

\begin{proof}
Only the first or last $2m$ B-splines contribute to the one-sided derivatives
of orders $0,\dots,2m-1$ at the corresponding end.

For (i), $K_C(\cdot,t_k)$ satisfies the boundary conditions and solves
$f^{(2m)}=0$ off $t_k$. Only its derivative of order $2m-1$ jumps there.
Thus the columns belong to $\mathcal S_{V,P}$ and are independent, their
jumps occurring at distinct knots. From any $f\in\mathcal S_{V,P}$ subtract
the combination of columns matching its jumps. The remainder is a single
polynomial of degree below $2m$ satisfying the boundary conditions, hence
belongs to $\ker\mathcal L_C=\{0\}$.

For (ii), with end knots repeated $2m$ times, the matrix of these derivatives
at either end is triangular with nonzero diagonal. For $K\ge2m$ the two groups
are disjoint, so $f\mapsto(\gamma f,d_f)$ maps $\mathcal S$ onto $\R^{4m}$.
The boundary conditions cut out a Lagrangian subspace of codimension $2m$.
Their rank on $\mathcal S$ is therefore $2m$, leaving dimension $K+2m-2m=K$.
\end{proof}

Part~(ii) can fail for small $K$: with no interior knots the natural conditions
$f''=f'''=0$ at both ends leave every line. The covariance columns in (i)
need not be local, but a B-spline basis need change only at the ends
(Figure~\ref{fig:basis}). For $(V,P)=(\R^4,0)$ the natural cubic continues
linearly from the outermost interior knots to $0$ and $1$.

Software that evaluates $f^{(2m-1)}(1)$ as a right limit may return
zero and silently drop the condition.

The same linear constraints apply to shape-restricted fits. In the usual cubic
I-spline expansion with an intercept and nonnegative spline coefficients,
$f'(0)$ depends only on the first spline coefficient and $f'(1)$ only on the
last. A clamped end sets the corresponding coefficient to zero and fixes the
endpoint value. A pinned end fixes the value and curvature, not the slope.
Pinning both values to zero leaves only the zero monotone fit; periodicity
allows any constant but nothing else.

\clearpage
\section{Estimation}\label{sec:scope}

A singular covariance fixes some endpoint contrasts at zero, whereas a singular
precision leaves some directions unpenalized.

Suppose we observe $X=\tau B+\mathcal EY$ at $s_1,\dots,s_n$ with independent $N(0,\sigma^2)$
errors, where $Y\sim N(0,\tau^2 C)$ is independent of $B$. Fix $\tau,\sigma>0$.
Let $y$ be the observation vector, $F_{ij}=H_j(s_i)$ and
$\Sigma=\tau^2\bigl(\kD(s_i,s_j)\bigr)_{ij}+\sigma^2I$. Assume $F$ has full
column rank. Treating $Y$ as fixed gives
\[
 G=F^\T\Sigma^{-1}F,\qquad
 \widehat Y=G^{-1}F^\T\Sigma^{-1}y,\qquad
 \widehat Y\mid Y\sim N(Y,G^{-1}).
\]
Contrasts annihilating $F$ are independent of $\widehat Y$, and their
likelihood $L_{\mathrm R}$ does not involve $C$. With a consistent normalization,
\[
 L(\tau,\sigma,C)=L_{\mathrm R}(\tau,\sigma)\cdot\phi\bigl(\widehat Y;\,0,\ \tau^2C+G^{-1}\bigr),
\]
where $\phi$ denotes a Gaussian density. For $z=G^{1/2}\widehat Y$, the
covariance is $I+\tau^2G^{1/2}CG^{1/2}$. At fixed eigenvalues the density is
largest with a leading eigenvector along $z$ if $z\ne0$. Increasing any
other eigenvalue above one enlarges the determinant without changing the
quadratic term. The optimal leading eigenvalue is $\max(1,r)$, where
$r=z^\T z=\widehat Y^\T G\widehat Y$. This also covers $z=0$, so
\[
 \tau^2\widehat C=
 \begin{cases}
 (1-1/r)\,\widehat Y\widehat Y^\T,& r>1,\\
 0,& r\le1 .
 \end{cases}
\]
The estimate has rank at most one. However densely we sample a curve, we still
have only one realization of its endpoint state. Independent curves sharing $C$
contribute independent Gaussian factors.

To leave $d$ identifiable null directions free, give their coefficients
variance $v$. As $v\to\infty$, the log likelihood is $-\tfrac d2\log v+O(1)$.
Adding $\tfrac d2\log v$ gives the restricted log likelihood in the limit, up to
a normalization constant.

With all polynomials of degree below $m$ as fixed effects, let $D$ be an
$m\times 2m$ matrix of full row rank with $\ker D=\ker Q$. If $A$ forms
contrasts removing only these fixed effects, then $AF$ vanishes on $\ker D$,
so $AF=RD$ for some $R$. The contribution of the endpoint state to the
contrast covariance is therefore $\tau^2R(DCD^\T)R^\T$. At most $m(m+1)/2$
of the $m(2m+1)$ covariance parameters enter their likelihood.

For cubics we may take
\[
 D\gamma f=\bigl(f(1)-f(0)-f'(0),\,f'(1)-f'(0)\bigr)^\T .
\]
Thus at most three parameters, rather than ten, enter their likelihood.
For clamped--free, pinned--pinned, pinned--sliding and anti-periodic ends,
$P=0$ and $V$ complements $\ker D$. Adding a free line therefore gives the
same fit and restricted likelihood as the natural spline by the complement
argument in Section~\ref{sec:nullspaces}. For integrated Brownian motion
this is Wahba's construction, read backwards.

At fixed order and scale, the endpoint state contains all the information about
$C$ in a noiseless path. The independent clamped bridge has the same law for every
$C$. Thus, as for the endpoint Gaussian laws, two path laws are mutually absolutely
continuous if their endpoint covariances have the same range and mutually singular
otherwise.

\paragraph{Acknowledgment.} Claude (Anthropic) assisted with exploring
mathematical ideas, numerical and symbolic verification, and drafting. All
content has been reviewed by the author, who takes full responsibility for it.


\begin{thebibliography}{99}
\bibitem{ansley1985}
C.~F.~Ansley and R.~Kohn.
Estimation, filtering, and smoothing in state space models with incompletely specified initial conditions.
\emph{Annals of Statistics}, 13(4):1286--1316, 1985.

\bibitem{birman1956}
M.~Sh.~Birman.
On the theory of self-adjoint extensions of positive definite operators.
\emph{Matematicheski\u{\i} Sbornik (N.S.)}, 38(80):431--450, 1956.

\bibitem{granovskyi2018}
Ya.~I.~Granovskyi and L.~L.~Oridoroga.
Krein--von Neumann extension of an even order differential operator on a finite interval.
\emph{Opuscula Mathematica}, 38(5):681--698, 2018.

\bibitem{grubb2009}
G.~Grubb.
\emph{Distributions and Operators}.
Graduate Texts in Mathematics, vol.~252.
Springer, New York, 2009.

\bibitem{kimeldorf1970}
G.~S.~Kimeldorf and G.~Wahba.
A correspondence between Bayesian estimation on stochastic processes and smoothing by splines.
\emph{Annals of Mathematical Statistics}, 41(2):495--502, 1970.

\bibitem{kohn1987}
R.~Kohn and C.~F.~Ansley.
A new algorithm for spline smoothing based on smoothing a stochastic process.
\emph{SIAM Journal on Scientific and Statistical Computing}, 8(1):33--48, 1987.

\bibitem{krein1947}
M.~G.~Kre\u{\i}n.
The theory of self-adjoint extensions of semi-bounded Hermitian transformations and its
applications.~I, II.
\emph{Matematicheski\u{\i} Sbornik (N.S.)}, 20(62):431--495 and 21(63):365--404, 1947.

\bibitem{kuchment2004}
P.~Kuchment.
Quantum graphs: I. Some basic structures.
\emph{Waves in Random Media}, 14(1):S107--S128, 2004.

\bibitem{lorentz1983}
G.~G.~Lorentz, K.~Jetter and S.~D.~Riemenschneider.
\emph{Birkhoff Interpolation}.
Encyclopedia of Mathematics and its Applications, vol.~19.
Cambridge University Press, Cambridge, 1984.

\bibitem{polya1931}
G.~Pólya.
Bemerkung zur Interpolation und zur Näherungstheorie der Balkenbiegung.
\emph{Zeitschrift für Angewandte Mathematik und Mechanik}, 11(6):445--449, 1931.

\bibitem{raket2026classification}
L.~L.~Raket.
Brownian covariances on an interval: a complete endpoint classification.
arXiv:2610.36762, 2026.

\bibitem{reinsch1967}
C.~H.~Reinsch.
Smoothing by spline functions.
\emph{Numerische Mathematik}, 10(3):177--183, 1967.

\bibitem{tong1969}
P.~Tong.
Exact solution of certain problems by finite-element method.
\emph{AIAA Journal}, 7(1):178--180, 1969.

\bibitem{vishik1952}
M.~I.~Vishik.
On general boundary problems for elliptic differential equations.
\emph{Trudy Moskovskogo Matematicheskogo Obshchestva}, 1:187--246, 1952.
English translation: \emph{American Mathematical Society Translations, Series~2}, 24:107--172, 1963.

\bibitem{wahba1990}
G.~Wahba.
\emph{Spline Models for Observational Data}.
CBMS-NSF Regional Conference Series in Applied Mathematics, vol.~59.
SIAM, Philadelphia, 1990.

\bibitem{wecker1983}
W.~E.~Wecker and C.~F.~Ansley.
The signal extraction approach to nonlinear regression and spline smoothing.
\emph{Journal of the American Statistical Association}, 78(381):81--89, 1983.

\bibitem{zettl2005}
A.~Zettl.
\emph{Sturm--Liouville Theory}.
Mathematical Surveys and Monographs, vol.~121.
American Mathematical Society, Providence, RI, 2005.
\end{thebibliography}
\end{document}